\documentclass[preprintnumbers,amsmath,amssymbm,preprint]{revtex4}
\usepackage{epsfig}
\usepackage{graphicx}
\usepackage{amssymb}

\begin{document}
\title{The circular Sisyphus random walk model}
\author{Shahar Hod}
\affiliation{The Ruppin Academic Center, Emeq Hefer 40250, Israel}
\affiliation{ }
\affiliation{The Hadassah Institute, Jerusalem 91010, Israel}
\date{\today\ \ Email: shaharhod@gmail.com}

\begin{abstract}
\ \ \ We study, using analytical techniques, the time-dependent behavior of the circular Sisyphus random walk model, 
an infinite stochastic Markov chain whose dynamics is determined by the following jumping rule: 
at every discrete time step the walker has a finite probability $q$ to move one step upward towards her target at 
the top of the `ladder' and a complementary probability $1-q$ 
to fall back to her initial position, resulting in the need to restart the climbing process. 
A climber who reaches her target after making $x_0$ upward steps in a row (without a single stumble in between) 
is doomed to restart the circular Sisyphean process all over again from the bottom of the ladder. 
We determine the time-dependent success rate function $S(t;q,x_0)$ of the system, the fraction of circular 
Sisyphus random climbers who reach their target after making exactly $t$ steps. 
We identify a special family of initial conditions that leads to stationary configurations of the circular 
random climbers with constant (time-independent) success rate functions. 
Interestingly, it is explicitly proved that, for generic initial conditions, 
the characteristic relaxation time of the system towards an equilibrium steady-state 
configuration is independent of the size $x_0$ of the system and it diverges in the deterministic 
$q\to1$ limit. 
The analytically derived results are used to analyze
the underlying dynamics of the `conditional success game', a highly risky
investment strategy in which a reward $P(x_0)$, which is a monotonically increasing function of the height $x_0$ of the challenge, 
is offered to agents who succeed in making $x_0$ successful steps in a row.
\end{abstract}
\bigskip
\maketitle

\section{Introduction}

Random walk models are often used in the scientific literature to provide useful quantitative descriptions 
of complex statistical phenomena that appear naturally
in physics, chemistry, biology, ecology, human sciences, and economics \cite{RW1,RW2,RW3,RW4,RW5,RW6}. 

In particular, stochastic processes describing random walkers with targets 
are useful in studies of complex adaptive systems \cite{DV2,Jsp,Hodetl}, in 
analyzing the phenomena of polymer adsorption \cite{DV4} and absorbing-state phase transitions \cite{DV1}, 
in quantitative studies of granular segregation models \cite{DV3}, and in biological models of epidemic spreading \cite{DV5}. 
The dynamics of stochastic random walk systems in the presence of a target can be 
characterized by a time-dependent success rate function $S(t)$ that quantifies 
the fraction of walkers who reach their target after making exactly $t$ random steps. 

In recent years there is a growing scientific interest in random walk models with 
restart mechanisms that may suddenly bring the system to its starting position 
\cite{RS1,RS2,RS3,RS4,RS5,Sisy,Hodanp,Hodbia,Hodmpt,HodAA}. 
In the present work we shall study, using analytical techniques, the dynamics of a Sisyphus random climb (random walk) model 
which is characterized by {\it two} restart mechanisms: 
\newline
(1) At each time step the Sisyphus climber has a finite probability $1-q$ 
to stumble and fall back to the bottom of a `ladder'. 
\newline
(2) In addition, the present stochastic model is extremely cruel from the point of view of the climber 
in the sense that a Sisyphus climber who reaches her
target at the top of the ladder is doomed to fall back to the bottom of the ladder. 

The total number of Sisyphus climbers in 
our circular Sisyphus random walk model is a conserved quantity in the sense that 
a climber who falls back to the bottom of the ladder (either because she 
stumbled before reaching her target or because she succeeded in reaching the top of the ladder) is
forced to restart the climbing process all over again.

The circular climbing-and-falling stochastic Sisyphean process that we shall analyze in this work may represent, for example, the 
physically interesting process of Doppler laser cooling \cite{Cohe1,Cohe2}. It may also be realized 
in the more mundane repetitive process of formation-and-collapse of a house of cards.  

The main goal of the present paper is to determine the time-dependent functional behavior of 
the success rate function $S(t)$ that characterizes the dynamics of the 
circular Sisyphus random walk model. 
In particular, using {\it analytical} techniques, we shall explicitly prove that the system evolves towards 
stationary configurations whose spatial distributions depend on the upward jumping probability $q$ of the climbers 
and the number $x_0$ of levels in the ladder. 
Intriguingly, below we shall show that the characteristic relaxation time of the system towards the stationary configurations 
depends solely on the jumping probability $q$ of the circular Sisyphus random climbers. 

\section{Description of the system}

We shall study, using analytical techniques, the time-dependent functional behavior 
of the success rate function $S(t;q,x_0)$, which describes the fraction of circular 
Sisyphus random climbers who reach their target by making $x_0$ upward jumps in a row \cite{Notenx0}
after making a total of $t$ discrete time steps.  
 
The circular Sisyphus climber starts her dynamics at the $h(t=0)$-th level of a discrete `ladder' 
[with $0\leq h(t=0)\leq x_0-1$], a distance of $1\leq x_0-h(t=0)\leq x_0$ upward jumps from the top of 
the ladder (the target) at $h=x_0$. 
Each discrete time step is characterized by a finite probability $q$ to make an upward unit step towards the target 
and a complementary probability $1-q$ to stumble and fall back all the way to the bottom of the ladder. 
The process is extremely cruel in the sense that a Sisyphus climber who finally reaches her target at the 
top of the ladder (by making $x_0$ upward steps in a row without a single stumble in between) 
is forced to restart the circular Sisyphean climbing process all over again from the bottom of the ladder. 

The time-dependent dynamics of the circular Sisyphus random climb model can be summarized by the following 
compact jumping rule \cite{Noteqn1} 
\begin{equation}\label{Eq1}
h(t+1)=
\begin{cases}
h(t)+1& \ \text{for $h(t)<x_0-1$ with probability $q$}\ ;
\\ 0 & \ \text{for $h(t)<x_0-1$ with probability $1-q$}\  ;
\\ 0 & \ \text{for $h(t)=x_0-1$ with probability $1$}\  .
\end{cases}
\end{equation}

The evolution rule (\ref{Eq1}) is supplemented by a $x_0$-dimensional set of initial conditions,
\begin{equation}\label{Eq2}
\{N_0(t=0),N_1(t=0),...,N_{x_0-1}(t=0)\}\  ,
\end{equation}
which describes the initial locations of the Sisyphus random climbers along the discrete levels of the ladder. 
It is convenient to use the simple time-independent normalization condition
\begin{equation}\label{Eq3}
\sum_{k=0}^{x_0-1} N_k(t)=1\  ,
\end{equation}
where $N_k(t)$ is the fraction of circular Sisyphus random climbers who are located at the $k$th level of the ladder 
after making a total of $t$ discrete time steps. 

\section{The time-dependent success rate function $S(t;q,x_0)$ of the circular Sisyphus random climbers}

In the present section we shall use analytical techniques in order to determine the functional behavior of the 
success rate function $S(t;q,x_0)$ which quantifies the normalized number of circular 
Sisyphus random climbers who reach their target (by making $x_0$ upward jumps in a row \cite{Notenx0}) at time $t$. 
To this end, we shall first derive an analytical recurrence relation for the time evolution of this 
physically interesting dimensionless quantity. 

\subsection{The characteristic recurrence relation of the circular Sisyphus random climb model}

Taking cognizance of the jumping rule (\ref{Eq1}), one finds the relation
\begin{equation}\label{Eq4}
S(t;q,x_0)=q\cdot N_{x_0-1}(t-1)=q^2\cdot N_{x_0-2}(t-2)=\cdots =q^{x_0}\cdot N_0(t-x_0)\
\end{equation}
for the success rate function of the circular Sisyphus random climb model. 
The functional relation (\ref{Eq4}) reflects the fact that, according to the jumping rule (\ref{Eq1}) of the 
physical system, a circular Sisyphus random climber who is located at the bottom of the ladder must 
make $x_0$ upward jumps in a row in order to reach her target at the top of the ladder. 

In addition, using the falling probabilities of the circular Sisyphus random climbers in the jumping rule (\ref{Eq1}), 
one can express the fraction of climbers who are temporarily located at the bottom of the ladder in the form 
\begin{equation}\label{Eq5}
N_0(t-x_0)=1-q+q\cdot N_{x_0-1}(t-x_0-1)\  .
\end{equation}
The first term on the rhs of (\ref{Eq5}) reflects the fact that, at each time step, a Sisyphus random climber has a finite 
probability $1-q$ to stumble and fall back to the bottom of the ladder, whereas the second term on the rhs of (\ref{Eq5}) 
reflects the fact that a climber who is located at the ($x_0-1)$th level, one step below her target, 
has a probability $q$ to reach 
her target at the next time step (by making an upward jump), which would force her to fall back to the starting point 
of the circular Sisyphean climbing process. 

Substituting Eq. (\ref{Eq5}) into Eq. (\ref{Eq4}) and using the relation $S(t-x_0;q,x_0)=q\cdot N_{x_0-1}(t-x_0-1)$ [see 
the jumping rule (\ref{Eq1})], one obtains the discrete recurrence relation 
\begin{equation}\label{Eq6}
S(t;q,x_0)=q^{x_0}\cdot[1-q+S(t-x_0;q,x_0)]\  ,
\end{equation}
which determines the time evolution of the success rate function $S(t;q,x_0)$ 
of the circular Sisyphus random climb model (\ref{Eq1}). 
It is important to emphasize the fact that the master equation (\ref{Eq6}) is valid 
for $t>x_0$ \cite{Notesee}. In particular, the initial values $\{S(t=k;q,x_0)\}_{k=1}^{k=x_0}$ of the success rate function 
of the system are determined, using the jumping rule (\ref{Eq1}), 
from the initial distribution of the Sisyphus random climbers along the 
ladder [see the initial condition (\ref{Eq2})].

\subsection{Stationary configurations of the circular Sisyphus random climb model}

In the present subsection we shall explicitly prove that the circular Sisyphus random climb model (\ref{Eq1}) is 
characterized, for special initial conditions, by stationary configurations of the random climbers 
with a constant (time-independent) success rate function. 

In particular, according to the jumping rule (\ref{Eq1}), a stationary configuration of the Sisyphus random climbers 
should be characterized by the initial condition
\begin{equation}\label{Eq7}
{{N_{k+1}(t=0)}\over{N_{k}(t=0)}}=q\ \ \ \ \text{for}\ \ \ \ 0\leq k\leq x_0-2\  .
\end{equation}
Taking cognizance of Eq. (\ref{Eq7}) and the normalization condition (\ref{Eq3}), one 
finds the functional relation 
\begin{equation}\label{Eq8}
N_{k}(t=0)=N^{\text{stationary}}_k(t)={{q^{k}-q^{k+1}}\over{1-q^{x_0}}}\ \ \ \ \text{for}\ \ \ \ 0\leq k\leq x_0-1\
\end{equation}
for the stationary configurations that characterize the circular Sisyphus random climb model (\ref{Eq1}). 

Substituting $k=x_0-1$ for the nearest level to the target into the characteristic relation (\ref{Eq8}) 
of the stationary configurations and using 
the jumping rule (\ref{Eq1}), one finds the constant expression 
\begin{equation}\label{Eq9}
S^{\text{stationary}}(q,x_0)={{q^{x_0}-q^{x_0+1}}\over{1-q^{x_0}}}\  
\end{equation}
for the success rate function which characterizes the special initial conditions (\ref{Eq8}) of the system. 
As a consistency check, one can verify directly 
that the constant (time-independent) value (\ref{Eq9}) of the stationary 
success rate function is indeed a valid solution of the fundamental master equation (\ref{Eq6}).

\subsection{The time-dependent success rate function of the circular Sisyphus random climb model}

In the present subsection we shall analyze the temporal functional behavior of the success rate function $S(t;q,x_0)$ which 
characterizes the dynamics of the circular Sisyphus random climbers with generic initial conditions. 

Intriguingly, and most importantly for our analysis, one finds that the recurrence relation (\ref{Eq6}) can 
be solved analytically to yield the generic functional form  
\begin{equation}\label{Eq10}
S(t;q,x_0)={{q^{x_0}-q^{x_0+1}}\over{1-q^{x_0}}}+C(t;x_0)\cdot q^t\
\end{equation}
for the time-dependent success rate function of the system, where \cite{Notec0} 
\begin{equation}\label{Eq11}
C(t;x_0)=
\begin{cases}
\sum_{k=1}^{k=x_0} c_k(-1)^{kt}e^{i\pi{{k}\over{x_0}}t} & \ \text{for odd values of $x_0$}\ ;
\\ \sum_{k=1}^{k=x_0/2} [d_k+{\tilde d_k}(-1)^{t}]e^{i\pi{{2k}\over{x_0}}t} & \ \text{for even values of $x_0$}\  .
\end{cases}
\end{equation}
Interestingly, from Eq. (\ref{Eq11}) one finds that the function $C(t;x_0)$
is a periodic function of time (of the number $t$ of jumps taken) with a period $x_0$. 

It is important to point out that $q^t\to0$ for $t\to\infty$ and that the function $C(t;x_0)$ is bounded, 
implying that the time-dependent success rate function (\ref{Eq10}), which characterizes the dynamics of the 
circular Sisyphus random climb model (\ref{Eq1}), 
approaches asymptotically to the finite {\it constant} value
\begin{equation}\label{Eq12}
S(t\to\infty;q,x_0)={{q^{x_0}-q^{x_0+1}}\over{1-q^{x_0}}}\  .
\end{equation}
The finite asymptotic behavior (\ref{Eq12}) of the success rate function 
reflects the circular boundary conditions that characterize the system. In particular, our model is characterized by 
a conservation of the total number of circular Sisyphus random climbers during the evolution. 

The coefficients $\{c_k\}_{k=1}^{k=x_0}$ and $\{d_k,\tilde d_k\}_{k=1}^{k=x_0/2}$ in the 
time-dependent (asymptotically {\it decaying}) term $C(t;x_0)\cdot q^t$ [see Eq. (\ref{Eq10})] can be 
determined by the initial values $\{S(t=k;q,x_0)\}_{k=1}^{k=x_0}$ of the success rate function. 
To illustrate this, we shall now present some examples:
\newline
(1) For $x_0=1$ one finds from Eqs. (\ref{Eq10}) and (\ref{Eq11}) the relation
\begin{equation}\label{Eq13}
S(t;q,x_0=1)=q+c_1\cdot q^t\  .
\end{equation}
In this case all the walkers are initially located at the bottom of the ladder, 
\begin{equation}\label{Eq14}
N_0(t=0)=1\  ,
\end{equation}
which implies [see Eq. (\ref{Eq1})]
\begin{equation}\label{Eq15}
S(t=1,q,x_0=1)=q\  .
\end{equation}
From Eqs. (\ref{Eq13}) and (\ref{Eq15}) one finds the trivial (time-independent) functional relation
\begin{equation}\label{Eq16}
S(t;q,x_0=1)=q\  
\end{equation}
for the success rate function of the system. 
\newline
(2) For $x_0=2$ one finds from Eqs. (\ref{Eq10}) and (\ref{Eq11}) the relation
\begin{equation}\label{Eq17}
S(t;q,x_0=2)={{q^2}\over{1+q}}+[(-1)^t d_1+\tilde d_1]\cdot q^t\  .
\end{equation}
Denoting
\begin{equation}\label{Eq18}
N_0(t=0)=a\ \ \ ; \ \ \ N_1(t=0)=1-a\  ,
\end{equation}
one finds the initial conditions [see Eq. (\ref{Eq1})]
\begin{equation}\label{Eq19}
S(t=1,q,x_0=2)=q\cdot (1-a)\ \ \ ; \ \ \ S(t=2,q,x_0=2)=q^2\cdot a\  .
\end{equation}
From Eqs. (\ref{Eq17}) and (\ref{Eq19}) one obtains the time-dependent functional relation
\begin{equation}\label{Eq20}
S(t;q,x_0=2)={{q^2}\over{1+q}}+{{a(1+q)-1}\over{1+q}}\cdot\cos(\pi t)
\cdot q^t\ 
\end{equation}
for the success rate function of the system. 

It is worth pointing out that, in accord with the analytically derived functional expression (\ref{Eq8}) for the 
stationary configurations of the circular Sisyphus random climb model, 
the time-dependent (oscillatory) term in (\ref{Eq20}) vanishes for $a=(1+q)^{-1}$. 
\newline
(3) For $x_0=3$ one finds from Eqs. (\ref{Eq10}) and (\ref{Eq11}) the relation
\begin{equation}\label{Eq21}
S(t;q,x_0=3)={{q^3}\over{1+q+q^2}}+\sum_{k=1}^{k=3} c_k(-1)^{kt}e^{i\pi{{k}\over{3}}t}\cdot q^t\  .
\end{equation}
Denoting
\begin{equation}\label{Eq22}
N_0(t=0)=a\ \ \ ; \ \ \ N_1(t=0)=b\ \ \ ; \ \ \ N_2(t=0)=1-a-b\  ,
\end{equation}
one finds the initial conditions [see Eq. (\ref{Eq1})]
\begin{equation}\label{Eq23}
S(t=1,q,x_0=3)=q\cdot (1-a-b)\ \ \ ; \ \ \ S(t=2,q,x_0=3)=q^2\cdot b\ \ \ ; \ \ \ S(t=3,q,x_0=3)=q^3\cdot a\  .
\end{equation}
From Eqs. (\ref{Eq21}) and (\ref{Eq23}) one obtains the relations
\begin{equation}\label{Eq24}
c_1={{(1+i\sqrt{3})aq+2a+2bq+(1-i\sqrt{3})b-2}\over
{3+i\sqrt{3}(1+2q)}}\  ,
\end{equation}
\begin{equation}\label{Eq25}
c_2={{(1+i\sqrt{3})aq+(-1+i\sqrt{3})a-(1-i\sqrt{3})bq-2b+(1-i\sqrt{3})}\over
{3q+i\sqrt{3}(2+q)}}\  ,
\end{equation}
and 
\begin{equation}\label{Eq26}
c_3=0\  .
\end{equation}
Substituting Eqs. (\ref{Eq24}), (\ref{Eq25}), and (\ref{Eq26}) into Eq. (\ref{Eq21}), one obtains 
the (rather cumbersome) time-dependent functional expression
\begin{eqnarray}\label{Eq27}
S(t;q,x_0=3)={{q^3}\over{1+q+q^2}}+ 
\Big[\Big(a-{{1}\over{1+q+q^2}}\Big)\cdot\cos\Big({{2\pi t}\over{3}}\Big)-&& \nonumber \\ 
{{1}\over{\sqrt{3}}}\Big(a+2b-{{1+2q}\over{1+q+q^2}}\Big)\cdot\sin\Big({{2\pi t}\over{3}}\Big)
\Big]\cdot q^t  \ 
\end{eqnarray}
for the success rate function of the system. 

It is worth emphasizing the fact that, in accord with the analytically derived functional expression (\ref{Eq8}) for the 
stationary configurations of the system, the time-dependent oscillatory term in (\ref{Eq27}) 
vanishes for the particular initial conditions $a=1/(1+q+q^2)$ with $b=q/(1+q+q^2)$. 

\section{The conditional success game}

In the present section we shall analyze, using the analytically derived results
of the previous sections, the underlying dynamics 
of the `conditional success game'. In this popular game of luck, which may mimic highly
risky strategies of investment, the agent (the random climber) receives
a reward only if she makes $x_0$ successful bets in a row (without a single failed bet 
in between). The critical number $x_0$ of successful bets in a row, which is required in order to receive the reward, 
is chosen and declared by the agent at the beginning of the game. 

What makes this game especially interesting is the fact that the offered prize $P(x_0)$ is a monotonically
increasing function of the height of the challenge, the required number $x_0$ of successful bets in a row. 
The agent may therefore be tempted to increase the risk by choosing $x_0>1$.

It is physically interesting to ask: Given a monotonically increasing reward function $P(x_0)$, which is offered for a 
lucky agent (a lucky climber) who succeeds in making $x_0$ successful bets in a row, 
what is the statistically best
(optimal) value of $x_0$ to be chosen by the agent at the beginning of this highly risky game? 

The answer to this practical question is given, 
for a given value of the single-bet success probability $q$, 
by the extremum point of the composed $x_0$-dependent reward rate function \cite{Notestat}
\begin{equation}\label{Eq28}
R(x_0;q)\equiv S^{\text{stationary}}(q,x_0)\times P(x_0)\  .
\end{equation}
In particular, our analysis reveals the interesting fact that there may exist 
a non-trivial {\it optimal} choice for the critical number $x_0$ of successful bets in a row 
which is required in order to maximize the reward rate function (\ref{Eq28}). 
For example, for reward functions $P(x_0)$ that grow monotonically as a power-law of the height $x_0$ 
of the challenge,
\begin{equation}\label{Eq29}
P(x_0)=A\cdot x_0^{\alpha}\ \ \ ; \ \ \ A,\alpha>0\  ,
\end{equation}
one finds from Eq. (\ref{Eq9}) that the extremum relation [see Eq. (\ref{Eq28})]
\begin{equation}\label{Eq30}
{{d[S^{\text{stationary}}(q,x_0)\times P(x_0)]}\over{dx_0}}=0\
\end{equation}
yields the characteristic functional expression
\begin{equation}\label{Eq31}
x_0^{\text{opt}}(q)=-{{W(-\alpha e^{-\alpha})+\alpha}\over{\ln(q)}}\
\end{equation}
for the statistically optimal value of the free parameter $x_0$, where 
$W(z)$ is the familiar Lambert W-function \cite{Notex0p,Notelof}. 
The corresponding optimal reward rate function $R(x_0^{\text{opt}},q)$
in the conditional success game is given by the $q$-dependent functional expression [see Eqs. (\ref{Eq9}),
(\ref{Eq28}), (\ref{Eq29}), and (\ref{Eq31})]
\begin{equation}\label{Eq32}
R^{\text{opt}}(q;\alpha)=A{{(1-q)\big[-{{W(-\alpha e^{-\alpha})+\alpha}\over{\ln(q)}}\big]^{\alpha}}\over
{e^{W(-\alpha e^{-\alpha})+\alpha}-1}}\  .
\end{equation}

In the $\alpha\gg1$ regime one can use the simple asymptotic behavior
\begin{equation}\label{Eq33}
W(-\alpha e^{-\alpha})\to0\ \ \ \text{for}\ \ \ \alpha\gg1\
\end{equation}
of the Lambert W-function in order to express the analytically derived optimal values (\ref{Eq31}) and (\ref{Eq32}), which 
characterize the conditional success game, in the remarkably compact functional forms
\begin{equation}\label{Eq34}
x_0^{\text{opt}}(q;\alpha\gg1)=-{{\alpha}\over{\ln(q)}}\
\end{equation}
and 
\begin{equation}\label{Eq35}
R^{\text{opt}}(q;\alpha\gg1)=A(1-q)\Big[-{{\alpha}\over{e\ln(q)}}\Big]^{\alpha}\  .
\end{equation}

\section{Summary and Discussion}

We have explored, using analytical techniques, the physical and mathematical properties of the circular 
Sisyphus random climb model, a stochastic processes 
which is characterized by {\it two} independent 
restart mechanisms [see Eq. (\ref{Eq1})]: (1) In each time step the Sisyphus climber has a finite
probability $1-q$ to stumble and fall back to the bottom of the ladder, 
and (2) A Sisyphus climber who reaches her target at the top 
of the ladder is doomed to fall back to the bottom of the ladder. In both cases the circular Sisyphus climber 
is forced to restart the climbing process all over again. 

The main results derived in this paper and their physical implications are as follows:

(1) We have derived the characteristic master equation (\ref{Eq6}), 
which controls the time evolution of the success rate function $S(t;q,x_0)$ of the system. 
This function determines the fraction of circular 
Sisyphus random climbers who reach their target at the top of the ladder after making exactly $t$ steps. 

(2) We have identified a special family of initial conditions [see Eq. (\ref{Eq8})] that leads to stationary distributions 
of the circular Sisyphus random climbers with the constant (time-independent) success rate 
function [see Eq. (\ref{Eq9})] 
\begin{equation}\label{Eq36}
S^{\text{stationary}}(q,x_0)={{q^{x_0}-q^{x_0+1}}\over{1-q^{x_0}}}\  .
\end{equation}

(3) It has been explicitly proved that the master equation (\ref{Eq6}) can be solved {\it analytically} 
to yield the remarkably compact functional expression [see Eqs. (\ref{Eq10}) and (\ref{Eq11})]
\begin{equation}\label{Eq37}
S(t;q,x_0)=S^{\text{stationary}}(q,x_0)+C(t;x_0)\cdot e^{-t/\tau}\ \ \ \ ; \ \ \ \ \tau(q)=-1/\ln(q)\
\end{equation}
for the time-dependent success rate function $S(t;q,x_0)$ of the circular Sisyphus random climb model (\ref{Eq1}), 
where $C(t;x_0)$ is a bounded periodic function of time (of the number $t$ of jumps taken) with a period $x_0$ which 
is determined by the initial spatial distribution (\ref{Eq2}) of the Sisyphus climbers. 

(4) The behavior of the circular Sisyphus random climb model is especially interesting in the $q\to1$ limit. 
To see this, we first point out that, in the exactly deterministic $q\equiv 1$ case with $N_0(t=0)=1$, the 
success rate function of the Sisyphus climbers is 
characterized by the simple periodic behavior $S(t;q=1,x_0)=1$ for $t=k\cdot x_0$ with $0<k\in\mathbb{N}$ 
and $S(t;q=1,x_0)=0$ otherwise. 
Intriguingly, one finds that an infinitesimally small change in the value of the upward jumping probability $q$ leads 
to a dramatic change in the behavior of the system at asymptotically late times. 
In particular, from Eqs. (\ref{Eq36}) and (\ref{Eq37}) one obtains the asymptotic functional relation
\begin{equation}\label{Eq38}
S(t\to\infty,q=1-\epsilon,x_0)={{1}\over{x_0}}-{{x_0+1}\over{2x_0}}\cdot\epsilon+O(\epsilon^2)\  ,
\end{equation}
which is independent of the initial spatial distribution of the Sisyphus climbers. 
The functional expression (\ref{Eq38}) reflects the fact that, in the $\epsilon\equiv1-q\ll1$ limit (but not for $q\equiv1$), 
the stationary circular Sisyphus climbers are distributed almost evenly between the $x_0$ levels of the ladder [see Eq. (\ref{Eq8})]:
\begin{equation}\label{Eq39}
N^{\text{stationary}}_k={{1}\over{x_0}}+{{x_0-2k-1}\over{2x_0}}\cdot\epsilon+O(\epsilon^2)\ \ \ \ \text{for}\ \ \ \ 0\leq k\leq x_0-1\
\end{equation}

(5) Interestingly, from the analytically derived functional expression (\ref{Eq37}) one deduces 
that, for generic initial conditions, the characteristic relaxation time 
\begin{equation}\label{Eq40}
\tau_{\text{relaxation}}=-{{1}\over{\ln(q)}}\
\end{equation}
of the circular Sisyphus random climbers towards their stationary state (\ref{Eq36}) 
is independent of the size $x_0$ of the system (independent of the height of the ladder). 
Moreover, one finds that the characteristic 
relaxation time (\ref{Eq40}) of the circular Sisyphus random climb model (\ref{Eq1}) 
diverges in the deterministic $q\to1$ limit. 


\noindent
{\bf ACKNOWLEDGMENTS}
\bigskip

This research is supported by the Carmel Science Foundation. I would
like to thank Yael Oren, Arbel M. Ongo, Ayelet B. Lata, and Alona B.
Tea for helpful discussions. 

\bigskip

\noindent
{\bf Data Availability Statement}
\newline
Data Availability Statement: No Data associated in the manuscript.


\begin{thebibliography}{99}
\bibitem{Notenx0} Note that a climber who starts her dynamics at the $h(t=0)$-th level of the 
ladder [with $0\leq h(t=0)\leq x_0-1$] has an opportunity to reach her target at time $x_0-h(t=0)$ by making 
only $x_0-h(t=0)$ upward jumps in a row (without a single stumble in between).
\bibitem{Noteqn1} We shall assume that $q\neq1$ in the Sisyphus random climb model.
\bibitem{Notesee} Note that Eq. (\ref{Eq5}) contains the term $N_{x_0-1}(t-x_0-1)$ 
which is meaningful in the $t\geq x_0+1$ regime.
\bibitem{Notec0} Note that the coefficient $C(t;x_0)$ in the solution (\ref{Eq10}) 
for the success rate function $S(t;q,x_0)$ of the system can also be expressed in the forms 
$C(t;x_0)=\sum_{k=1}^{k=x_0} [\alpha_k\cos(\pi kt/x_0)+\tilde\alpha_k\sin(\pi kt/x_0)]$ 
for odd values of $x_0$ 
and $C(t;x_0)=\sum_{k=1}^{k=x_0/2} [\beta_k\cos(2\pi kt/x_0)+\tilde\beta_k\sin(2\pi kt/x_0)]$ 
for even values of $x_0$. 
In these mathematical forms it is clear that the coefficient $C(t;x_0)$ in Eq. (\ref{Eq10}) 
is a real-valued function as should be the case for probabilistic purposes. 
[See also the specific real-valued solutions (\ref{Eq16}), (\ref{Eq20}), and (\ref{Eq27}) 
for the success rate function $S(t;q,x_0)$ of the system].
\bibitem{Notestat} The results of the present section are valid for stationary systems and also for non-stationary systems in the 
late-time $t\gg -1/\ln(q)$ regime [see Eq. (\ref{Eq10}) and also Eq. (\ref{Eq40}) below] 
which are characterized by the success rate function (\ref{Eq9}).
\bibitem{Notex0p} Note that the numerator of (\ref{Eq31}) is positive (and thus also $x_0^{\text{opt}}$ is positive) in the 
$\alpha>1$ regime.
\bibitem{Notelof} Note that if $x_0^{\text{opt}}(q;\alpha)$ as given by Eq. (\ref{Eq31}) is not an integer
then, depending on the specific values of $q$ and $\alpha$, the optimal height value is given by $\left\lfloor{x_0^{\text{opt}}(q;\alpha)}\right\rfloor$ 
or $\left\lfloor{x_0^{\text{opt}}(q;\alpha)}\right\rfloor+1$, where
$\left\lfloor{z}\right\rfloor$ is the floor function (the largest
integer which is smaller than or equal to $z$).
\end{thebibliography}
\end{document}